\documentclass{llncs}
\usepackage{graphicx} % Required for inserting images
\usepackage{amsmath,amssymb}
\usepackage{todonotes}
\usepackage{comment}

\DeclareMathOperator{\mvc}{mvc}
\DeclareMathOperator{\evc}{evc}

\newcommand{\inv}[1]{{#1}^{-1}}
\newtheorem{observation}{Observation}
\newtheorem{remark*}{Remark}
\begin{document}
\title{Guarding Hamiltonian Graphs Eternally: Tight Bounds and Hardness}

\author{Jasine Babu~\orcidID{0000-0001-7223-8657}
\and
Pratik Ghosal~\orcidID{0000-0002-4416-5160}
\and
Cipriyano Simoes\thanks{Corresponding author}~\orcidID{0009-0009-3557-5094} 
}

\authorrunning{J. Babu, P. Ghosal and C. Simoes}
\institute{Indian Institute of Technology Palakkad, India
\email{ \{jasine@,pratik@,112204005@smail.\}iitpkd.ac.in}}
\maketitle

\begin{abstract}
Eternal vertex cover problem is a dynamic graph protection game variant of the classical vertex cover problem. The minimum number of guards required to protect a graph $G$ in this game is called the eternal vertex cover number of $G$, denoted as $\evc(G)$. The size of a minimum vertex cover of $G$ is the vertex cover number of $G$, denoted by $\mvc(G)$. It is well known that $\mvc(G)\le \evc(G)\le 2\mvc(G)$. There are infinitely many biconnected graphs of treewidth two for which  $\evc(G) \ge 2 \mvc(G) - k$, where $k$ is a small constant independent of $G$. 
Computing eternal vertex cover number is NP-hard even for bipartite graphs and its status for bounded treewidth graphs is a well-known open problem.

In this work, we show that for any Hamiltonian graph $G$, there is a defense strategy that uses at most $\frac{3}{2}\mvc(G)$ guards, thereby giving $\evc(G) \le \frac{3}{2}\mvc(G)$. For bounded treewidth Hamiltonian graphs, our algorithm yields a linear time $\frac{3}{2}$ factor approximation algorithm for computing $\evc(G)$. 
We also demonstrate an infinite subfamily of Hamiltonian graphs for which the upper bound is tight. The graphs of this family have treewidth three. The NP-hardness and approximation hardness of the eternal vertex cover problem on Hamiltonian graphs is also shown.   

 Halin graphs form a well-known subclass of Hamiltonian graphs. They are $3$-connected and have treewidth three. 
The algorithm for Hamiltonian graphs is extended to obtain a new algorithm for Halin graphs which gives a defense strategy that uses at most $\frac{4}{3}\mvc(G)$ guards. The new construction also works in linear time. It is also shown that for a defense using only $\evc(G)$ guards, the minimum number of configurations required for a Halin graph $G$ can grow linearly with the size of the graph.     
\end{abstract}


\section{Introduction}
A \textit{vertex cover} of a graph $G=(V, E)$ is a subset $S \subseteq V$ such that for every edge $e \in E$, at least one of the endpoints of $e$ is in $S$. A vertex cover of $G$ of minimum cardinality is called a \textit{minimum vertex cover} of $G$ and its size is the \textit{vertex cover number} of $G$, denoted as $\mvc(G)$. 
The \textit{vertex cover problem} takes a graph $G$ and an integer $k$ as inputs and has to decide whether $\mvc(G) \le k$ or not. 
This is a well known NP-complete~\cite{Karp72}  and APX-hard problem~\cite{dinur2005}. However, for some graph classes such as bounded treewidth graphs, chordal graphs and bipartite graphs, the problem is polynomial time solvable.  

Eternal vertex cover problem\footnote{There are two variants of this problem: one in which in each configuration, there is at most one guard per vertex and a second variant in which there is no such restriction. The results in this work apply for both variants.} is a related dynamic graph protection game, played between an attacker and a defender, in multiple rounds. To play this game on a graph $G$ with $k$ guards, the defender initially places these $k$ guards on vertices of her choice, forming an \textit{initial configuration}. In each round, the attacker chooses an edge $uv$ for attack.  In response, the defender has to reconfigure the guards so that (i) each guard is either retained in its position or moved to an adjacent vertex and (ii) at least one guard moves across the attacked edge. The guard movements of any one round are assumed to take place in parallel. If the guards cannot be reconfigured following these rules, the attacker wins. Otherwise, the resultant guard locations is the \textit{configuration} from which the attack-defense loop continues. If there is a successful defense strategy using $k$ guards that works against any possible infinite sequence of attacks, we say that $G$ is $k$-defendable and the set of configurations encountered in the game is called an \textit{eternal vertex cover class} of $G$ of size $k$. Each configuration in an eternal vertex cover class is an \textit{eternal vertex cover} of $G$. If both endpoints of an edge are without guards, then an attack on that edge cannot be defended. Hence, it follows that each eternal vertex cover of $G$ is also its vertex cover. The \textit{eternal vertex cover number} of $G$, $\evc(G)$, is the minimum  $k$ such that $G$ is $k$-defendable. 
The \textit{eternal vertex cover problem} takes a graph $G$ and an integer $k$ as inputs and has to decide whether $\evc(G) \le k$ or not. This problem is NP-hard even for bipartite graphs~\cite{misra2022eternal} and is APX-hard in general~\cite{BABU2021}, while it is polynomial time solvable for some classes like chordal graphs~\cite{BABU202187}. The complexity status of the problem for bounded treewidth graphs is a well known open problem. 

It is known~\cite{Klostermeyer2009} that for any graph $G$, $\mvc(G) \le \evc(G) \le 2\mvc(G)$ and there are tight examples for both extremes. 
For a cycle $C_n$ on $n$ vertices, $\mvc(C_n)=\evc(C_n)=\left\lceil\frac{n}{2}\right\rceil$, while for a path $P_n$ on $n$ vertices, $\evc(P_n)=n-1$, though $\mvc(P_n)=\left\lfloor\frac{n}{2}\right\rfloor$. These examples also show that the parameter $\evc$ is not monotone. 
Results from the literature show that for biconnected chordal graphs and biconnected internally triangulated graphs,  $\evc(G) \le \mvc(G)+1$~\cite{BABU2021}. There is an infinite family of biconnected graphs of treewidth two, for which the ratio $\frac{\evc(G)}{\mvc(G)}$ approaches the limit $2$, as the size of the graphs increases~\cite{BABU22newlb}.

In this work, we focus on the eternal vertex cover problem on Hamiltonian graphs. We show that the problem remains NP-hard and APX-hard for this class. We give an algorithm for Hamiltonian graphs that constructs an eternal vertex cover class for any Hamiltonian graph $G$ that requires at most $\frac{3}{2}\mvc(G)$ guards. We also show that the upper bound is tight, by demonstrating an infinite family of Hamiltonian graphs with unbounded vertex cover number, such that for every graph $G$ of this family, $\evc(G)=\frac{3}{2}\mvc(G)$.  

Interestingly, all graphs in this family which meet the upper bound tightly have treewidth exactly three, thereby showing that the upper bound is tight for the family of biconnected bounded treewidth graphs as well. The eternal vertex class constructed  by our algorithm for Hamiltonian graphs is based on the Hamiltonian cycle and a minimum vertex cover of the input graph and a linear time processing to combine them appropriately.
For bounded treewidth Hamiltonian graphs, a Hamiltonian cycle and a minimum vertex cover are linear time computable~\cite{ARNBORG198911,Bodleander1996}. Hence, for bounded treewidth Hamiltonian graphs, our method works in linear time and gives an eternal vertex cover class of size at most $\frac{3}{2}\mvc(G)$. 

Halin graphs are a well known subfamily of Hamiltonian graphs~\cite{Eppstein2016}. A Halin graph $G$ is constructed from a tree $T$ in which all non-leaf vertices are of degree at least $3$ and an induced cycle $C$ which connects the leaves of $T$. The cycle is added in such a way that $G$ is planar and $C$ is one of the faces in its planar embedding. 
For any Halin graph $G$, decomposing it into its underlying tree $T$ and cycle $C$ can be done in linear time~\cite{Eppstein2016}.  
Halin graphs are three connected and have treewidth three~\cite{Bodlaender98}.
Combining our algorithm for Hamiltonian graphs with some specic techniques known for Halin graphs, we obtain a linear time algorithm  that constructs an eternal vertex cover class for any Halin graph $G$ that requires at most $\frac{4}{3}\mvc(G)$ guards.
This improves the previously known upper bound~\cite{bgsevchalin} of $\frac{3}{2}\mvc(G)$ for eternal vertex cover number of Halin graphs.

The eternal vertex cover class obtained for Halin graphs using our method has just two configurations. It is interesting to ask whether Halin graphs have eternal vertex cover classes that require exactly $\evc(G)$ guards for defense and only constantly many configurations. 
We answer this question in the negative, by showing an infinite subfamily of Halin graphs for which any defense strategy using $\evc(G)$ guards requires the eternal vertex cover class to have number of configurations to be at least linear in the size of the graph. The exact complexity status of the eternal vertex cover problem for Halin graphs and more generally for bounded treewidth graphs still remains open.

%Possible results to add in this if possible
%\begin{itemize}
      %\item Finite graph example in general halin (caterpillar halin) which reach the upper of $5/4$.
   % \item Biconnected outerplanar graph $\rho \geq \frac{4}{3}$ lower bound result.

    %\item Extending the new approx algo to biconnected outerplanar.
    
%\end{itemize}

%Other things to be included
%\begin{itemize}
 %   \item  tight upper bound example of 3/2 for Hamiltonian graphs
   % \item tight upper bound for biconnected outerplanar of 4/3. 
    
%\end{itemize}

\section{A two configuration defense strategy for Hamiltonian graphs}
In this section, we describe the construction of an eternal vertex cover class with just two configurations, for any Hamiltonian graph. We show that this construction can be done in linear time,  given a Hamiltonian cycle and a vertex cover $S$ of the input graph $G$. Further, the eternal vertex cover class obtained is shown to have size at most $\max(|S|, |V(G)|-k)$, where $k$ is the number of connected components of the induced subgraph $G[S]$.  

Let $G$ be any Hamiltonian graph and let $H$ be its  Hamiltonian cycle. For any subset $U \subseteq V(G)$, we will use
$\overline{U}$ to denote the complement set $V(G) \setminus U$. 
Without loss of generality,  we number the vertices of $G$ from $0$ to $n-1$ as per the order of $H$.  We can define a successor map $\sigma: V(G) \mapsto V(G)$ based on the ordering given by $H$. i.e. for every $0 \leq i \leq n-1$, we define $\sigma(i)=i+1 \mod{n}$.
Observe that $\sigma$ is a bijection and $\inv\sigma$ is also a well defined function and is precisely the predecessor map given by $\inv\sigma(i) = i-1 \mod{n}$.
For any subset $A \subseteq V(G)$, let $\sigma(A)= \{ \sigma(a) \mid a \in A \}$ and $\inv\sigma(A)= \{ \inv\sigma(a) \mid a \in A \}$. 
For any two vertices $u$ and $v$, there is a unique subpath of $H$, $u=a_0, a_1, \ldots, a_k=v$ in which for each $0 \leq j \leq k-1$, $\sigma(a_j)=a_{j+1}$. This path will be referred to as the $\sigma$-path from $u$ to $v$.
For explaining our defense strategy, we define two basic types of movements. 

\begin{definition}[$\sigma$ movement, $\inv\sigma$ movement]\label{def:sigmamove}
    Let $\Phi$ be any subpath of $H$ and $C$ be a configuration of $G$. The $\sigma$ movement on $\Phi$ is defined as follows: 
    for every vertex $v \in V(\Phi)$, if $v \in C$ then the guard on $v$ moves to $\sigma(v)$.
    The $\inv\sigma$ movement of $\Phi$ is defined as follows:
    for every vertex $v \in V(\Phi)$, if $v \in C$ then the guard on $v$ moves to $\inv\sigma(v)$.
\end{definition}

\begin{definition}[restricted $\sigma$ movement, restricted $\inv\sigma$ movement]\label{def:restricted_sigma_move}
    Let $\Phi$ be any subpath of $H$ and $C$ be a configuration of $G$. The  restricted $\sigma$ movement on $\Phi$ is defined as follows: 
    for every vertex $v \in V(\Phi)$, if $v \in C$ and $\sigma(v) \notin C$, then the guard on $v$ moves to $\sigma(v)$.
    The restricted $\inv\sigma$ movement of $\Phi$ is defined as follows:
    for every vertex $v \in V(\Phi)$, if $v \in C$ and $\inv\sigma(v) \notin C$, then the guard on $v$ moves to $\inv\sigma(v)$.
\end{definition}
It may be noted that in the above definitions, the guard on $v$ may sometimes move to a vertex outside the path $\Phi$. 

\begin{lemma}\label{lem:hamiltonian_2config_move}
    Let $G$ be a Hamiltonian graph with $H$ as its Hamiltonian cycle. Let $A,B$ be two  vertex covers of $G$ satisfying $B = \sigma(A)$.
    Let $uv$ be an edge in $G$. Let $\Phi_1$ and $\Phi_2$ be two vertex disjoint subpath of $H$ as defined below:
    \begin{equation*}
         \Phi_1 = \begin{cases}
             \emptyset, ~~\text{if }v = \sigma(u) \\
             \text{$\sigma$-path from $\sigma(u)$ to }\inv\sigma(v), ~~\text{otherwise.} 
         \end{cases}
     \end{equation*}
     \begin{equation*}
         \Phi_2 = \begin{cases}
             \emptyset, ~~\text{if }u= \sigma(v) \\
             \text{$\sigma$-path from }\sigma(v)  \text{ to }\inv\sigma(u), ~~\text{otherwise.} \\ 
         \end{cases}
     \end{equation*}
    \begin{itemize}
        \item     Suppose that $u \in A$ and $v \notin A$. Starting from $A$, suppose in a movement (i) the guard on $u$ moves to $v$, (ii) a restricted $\inv\sigma$ movement is performed on $\Phi_1$ and (iii) a $\sigma$ movement is performed on $\Phi_2$. Then the resultant configuration will be same as $B$.
        
        \item    Suppose that $u \in B$ and $v \notin B$. Starting from $B$, suppose in a movement (i) the guard on $u$ moves to $v$, (ii) a  $\inv\sigma$ movement is performed on $\Phi_1$ and (iii) a restricted $\sigma$ movement is performed on $\Phi_2$. Then the resultant configuration will be same as $A$.
    \end{itemize}
 
\end{lemma}
\begin{proof}
% Requires \usepackage{tikz,graphicx}.

\begin{figure}[h]
\centering

\resizebox{\linewidth}{!}{%

%------------------------------------------------
% FIRST DRAWING: Starting configuration A
%------------------------------------------------

\begin{minipage}[c]{6.3cm}
\centering
\begin{tikzpicture}[scale=1.1,font=\small]

% Keep the same drawing dimensions as the second picture
\path[use as bounding box] (-2.8,-3.05) rectangle (2.8,2.65);

% Labels of the movements
\node[blue!70!black,fill=none,inner sep=0pt] at (0,-2.40)
{$\Phi_1$: restricted $\inv\sigma$ movement};

\node[blue!70!black,fill=none,inner sep=0pt] at (0,2.40)
{$\Phi_2$: $\sigma$ movement};

% Blue dashed paths
\draw[blue!80!black,densely dashed,line width=.8pt]
(194:2.10) arc (194:346:2.10);

\draw[blue!80!black,densely dashed,line width=.8pt]
(14:2.10) arc (14:166:2.10);

% Vertex labels
\node[left,fill=none] at (180:2) {$u$};
\node[right,fill=none] at (360:2) {$v$};

\node[left,fill=none] at (200:2.13) {$\sigma(u)$};
\node[right,fill=none] at (340:2.13) {$\sigma^{-1}(v)$};

\node[right,fill=none] at (20:2.13) {$\sigma(v)$};
\node[left,fill=none] at (160:2.13) {$\sigma^{-1}(u)$};

% Outer cycle
\draw[line width=.45pt] (0,0) circle (1.9);

% Chord uv
\draw[line width=.45pt] (-1.9,0)--(1.9,0);

% Red movement from u to v
\draw[red!85!black,line width=.85pt,->]
(-1.40,.14) -- node[above,fill=none,inner sep=1pt] {} (1.40,.14);

% Red movements along the lower part of the cycle
\draw[red!85!black,line width=.85pt,->]
(217:1.7) arc (217:203:1.7);

\draw[red!85!black,line width=.85pt,->]
(277:1.7) arc (277:263:1.7);

\draw[red!85!black,line width=.85pt,->]
(337:1.7) arc (337:323:1.7);

% Red movements along the upper part of the cycle
\draw[red!85!black,line width=.85pt,->]
(23:1.7) arc (23:37:1.7);

\draw[red!85!black,line width=.85pt,->]
(63:1.7) arc (63:77:1.7);

\draw[red!85!black,line width=.85pt,->]
(83:1.7) arc (83:97:1.7);

\draw[red!85!black,line width=.85pt,->]
(123:1.7) arc (123:137:1.7);

\draw[red!85!black,line width=.85pt,->]
(163:1.7) arc (163:177:1.7);

% Guards that stay in their positions
\node[red!85!black,fill=none,inner sep=0pt] at (240:1.6) {$\times$};
\node[red!85!black,fill=none,inner sep=0pt] at (300:1.6) {$\times$};

% Vertices of the outer cycle
% Green vertices carry guards

\fill[green!55!black] (-1.900,0) circle (2.35pt);
\fill[black] (-1.785,-0.650) circle (2.35pt);
\fill[green!55!black] (-1.456,-1.221) circle (2.35pt);
\fill[green!55!black] (-0.950,-1.645) circle (2.35pt);
\fill[black] (-0.330,-1.871) circle (2.35pt);
\fill[green!55!black] (0.330,-1.871) circle (2.35pt);
\fill[green!55!black] (0.950,-1.645) circle (2.35pt);
\fill[black] (1.456,-1.221) circle (2.35pt);
\fill[green!55!black] (1.785,-0.650) circle (2.35pt);
\fill[black] (1.900,0) circle (2.35pt);
\fill[green!55!black] (1.785,0.650) circle (2.35pt);
\fill[black] (1.456,1.221) circle (2.35pt);
\fill[green!55!black] (0.950,1.645) circle (2.35pt);
\fill[green!55!black] (0.330,1.871) circle (2.35pt);
\fill[black] (-0.330,1.871) circle (2.35pt);
\fill[green!55!black] (-0.950,1.645) circle (2.35pt);
\fill[black] (-1.456,1.221) circle (2.35pt);
\fill[green!55!black] (-1.785,0.650) circle (2.35pt);

% Caption below the first drawing
%\node[fill=none] at (0,-2.91) {Starting configuration \(A\)};

\end{tikzpicture}
\end{minipage}
\hspace{0.35cm}%
%------------------------------------------------
% SECOND DRAWING: Resulting configuration B
%------------------------------------------------
\begin{minipage}[c]{6.3cm}
\centering
\begin{tikzpicture}[scale=1.1,font=\small]

% Keep the same drawing dimensions as the first picture
\path[use as bounding box] (-2.8,-3.05) rectangle (2.8,2.65);

% Outer cycle
\draw[line width=.45pt] (0,0) circle (1.9);

% Chord uv
\draw[line width=.45pt] (-1.9,0)--(1.9,0);

% Vertices of the outer cycle
% Green vertices carry guards

\fill[green!55!black] (-1.900,0) circle (2.35pt);
\fill[green!55!black] (-1.785,-0.650) circle (2.35pt);
\fill[black] (-1.456,-1.221) circle (2.35pt);
\fill[green!55!black] (-0.950,-1.645) circle (2.35pt);
\fill[green!55!black] (-0.330,-1.871) circle (2.35pt);
\fill[black] (0.330,-1.871) circle (2.35pt);
\fill[green!55!black] (0.950,-1.645) circle (2.35pt);
\fill[green!55!black] (1.456,-1.221) circle (2.35pt);
\fill[black] (1.785,-0.650) circle (2.35pt);
\fill[green!55!black] (1.900,0) circle (2.35pt);
\fill[black] (1.785,0.650) circle (2.35pt);
\fill[green!55!black] (1.456,1.221) circle (2.35pt);
\fill[black] (0.950,1.645) circle (2.35pt);
\fill[green!55!black] (0.330,1.871) circle (2.35pt);
\fill[green!55!black] (-0.330,1.871) circle (2.35pt);
\fill[black] (-0.950,1.645) circle (2.35pt);
\fill[green!55!black] (-1.456,1.221) circle (2.35pt);
\fill[black] (-1.785,0.650) circle (2.35pt);

% Vertex labels
\node[left,fill=none] at (180:2) {$u$};
\node[right,fill=none] at (360:2) {$v$};

\node[left,fill=none] at (200:2) {$\sigma(u)$};
\node[right,fill=none] at (340:2) {$\sigma^{-1}(v)$};

\node[right,fill=none] at (20:2) {$\sigma(v)$};
\node[left,fill=none] at (160:2) {$\sigma^{-1}(u)$};

% Caption below the second drawing
%\node[fill=none] at (0,-2.91) {Resulting configuration \(B=\sigma(A)\)};

\end{tikzpicture}
\end{minipage}
}
\caption{The left side picture shows configuration $A$, where the vertices with guards are shown in green. The guard movements as per part 1 of the lemma, in response to attack on a chord $uv$ are also shown. The blue dashed outlines mark the paths \(\Phi_1\) and \(\Phi_2\). Red arrows show the guard movement, and a red \(\times\) marks a guard that does not move. The picture on the right shows the resultant configuration after the movements. It is identical to $B=\sigma(A)$.}

\label{fig:hamiltonian-movement-example}
\end{figure}
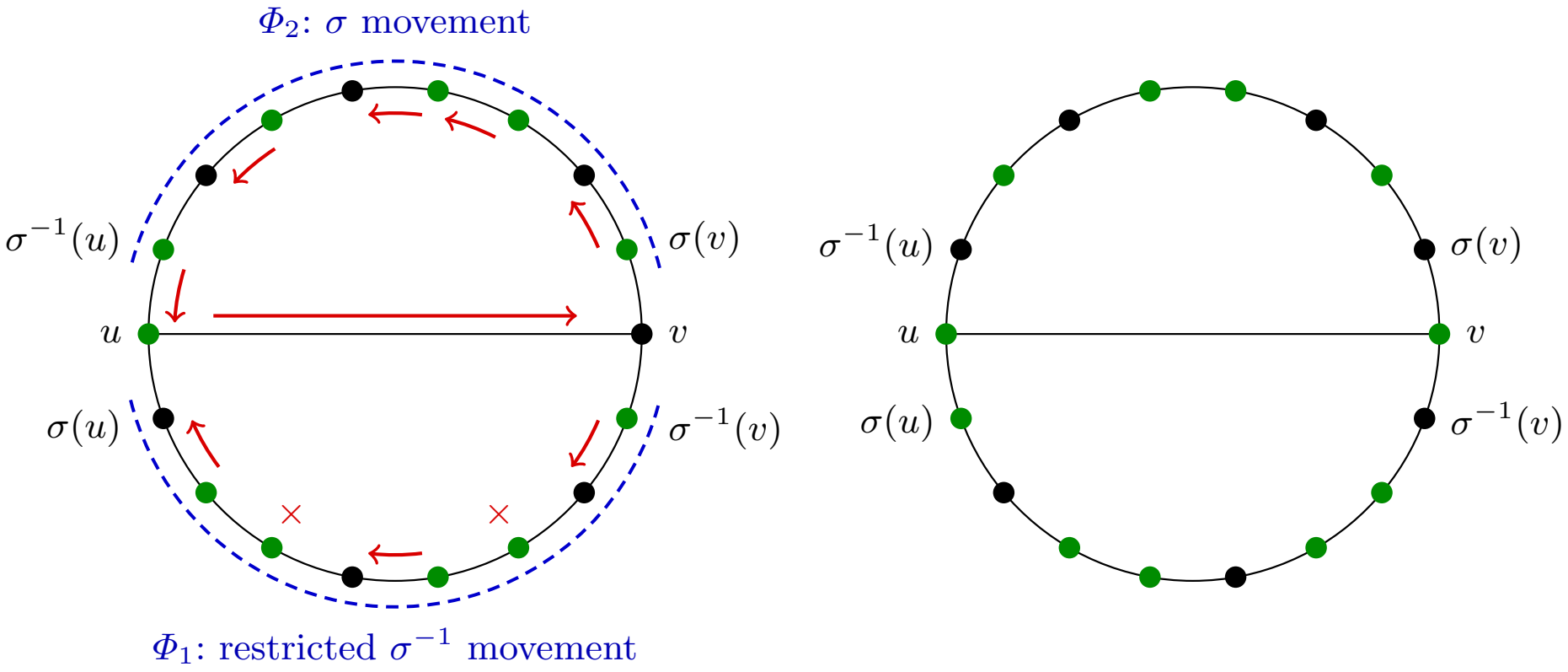

   Let $A$ be the starting configuration and let $uv$ be an edge such that $u \in A$ and $v \notin A$. Now, suppose that the guard movements are performed as mentioned in the first part of the lemma.
   See Figure~\ref{fig:hamiltonian-movement-example} for an illustration.
   Since the paths $\Phi_1$, $\Phi_2$ and the edge $uv$ are mutually vertex disjoint, no guard is moved more than once. 
   Also, a guard is moved across the attacked edge. Hence, it remains to show that for any vertex $x$, at most one guard is on $x$ in after the movements and $x$ has a guard in the resultant configuration if and only if $x \in B$.
   Consider any vertex $x$. For the rest of the proof, we will fix $y=\inv\sigma(x)$ and $z=\sigma(x)$. It suffices to show that at most one guard is on $x$ after the movements and $x$ has a guard in the resultant configuration if and only if $y =\inv\sigma(x) \in A$. We will consider different possibilities for $x$. 

\begin{itemize}
    \item When $x=v$: In this case, we have $x \notin A$ and so, $y \in A$. 
 It suffices to show that $x$ has exactly one guard in the resultant configuration.  As per the movement, we have a guard moving to $x=v$ from $u$ and so, $x \in B$. By the direction of movements, from $\Phi_1$ and $\Phi_2$ no guards can move to $x=v$. Thus, $x$ has exactly one guard in the resultant configuration. 
\item When $x=u$: In this case, we have $x \in A$ and the guard from $x=u$ moves to $v$. No guard moves to $x$ from $\Phi_1$. A guard moves from $\Phi_2$ to $x$ if and only if $y=\inv\sigma(u) \in A$. Thus $x$ is occupied in the resultant configuration if and only if $y \in A$ and $x$ has at most one guard. 

\item  When $x \in V(\Phi_2) \setminus \{ \sigma(v) \}$: In this case, $y \in V(\Phi_2)$.  As per the movement, if $x\in A$, the guard on $x$ will move to $z$. Further, if $y \in A$, then the guard on $y$ will move to $x$. This ensures that $x$ has at most one guard in the resultant configuration and $x$ is occupied in the resultant configuration if and only if $y \in A$. 

   \item When $x \in V(\Phi_2)$ and $x=\sigma(v)$: Here, $y=\inv\sigma(x)=v$ and by our assumption, $v \notin A$. So, it suffices to show that $x$ is not occupied in the resultant configuration. This is indeed the case because the guard on $x$ moves to $z$ and no guard moves to $x$.

 \item  If $x \in V(\Phi_1) \setminus \{ \sigma(u), \inv\sigma(v) \}$, then $y, z \in V(\Phi_1)$. (i) If $x \notin A$, then $y, z \in A$ and as per the guard movements defined, the guard from $z$ moves to $x$. Thus, as required, $x$ is occupied in the resultant configuration and only one guard is on $x$ (ii) If $x\in A$, then no guard moves to $x$ and the guard from $x$ moves to $y$ if and only if $y \notin A$.  This ensures at most one guard is on $x$ and $x$ is occupied if only if $y \in A$.

   \item When $x \in V(\Phi_1)$ and $x =\sigma(u)$:  We have $y=u \in A$. Hence, it suffices to show that $x$ has exactly one guard in the resultant configuration. Since $y=\inv\sigma(x) \in A$, no guard moves out from $x$ as per the movements. Hence, it suffices to show that a guard moves to $x$ if and only if $x \notin A$. If $z \in V(\Phi_1)$, the restricted $\inv\sigma$ movement on $\Phi_1$ ensures this. 
   If $z \notin V(\Phi_1)$, then $z=v \notin A$. In this case, $x \in A$, and no guard moves to $x$.

   \item When $x \in V(\Phi_1)$ and $x = \inv\sigma(v)$: In this case, $z=v$ and $v \notin A$. Hence, $x \in A$. 
   As per the movements, no guard can move to $x$. Hence, $x$ has at most one guard in the resultant configuration. As per the movements, the guard on $x$ moves to $y$ if and only if $y \notin A$. Hence, as required, $x$ is occupied in the resultant configuration if and only if $y \in A$. 
\end{itemize}
   Now, suppose the starting configuration is $B$ and the movements as per part 2 of the lemma are performed. In this case, we need to show that after the movements a vertex $x$ is occupied if and only if $x \in A$. We will show that the statement is symmetric to that of part 1. Observe the following:
   \begin{itemize}
       \item $A=\inv\sigma(B)$.
       \item Suppose $\Psi_1=\Phi_2$ and $\Psi_2=\Phi_1$. If $\Psi_1 \ne \emptyset$, then it is the $\inv\sigma$ path from $\inv\sigma(u)$ to $\sigma(v)$. Similarly, if $\Psi_2 \ne \emptyset$, then it is the $\inv\sigma$ path from $\inv\sigma(v)$ to $\sigma(u)$.
       Now, the movements in part 2 of the lemma are identical to the following: (i) a guard on $u$ moves to $v$ (ii) a restricted $\sigma$ movement is performed on $\Psi_1$ and (iii) a $\inv\sigma$ movement is performed on $\Psi_2$. 
   \end{itemize}
   Hence, in the statement of the second part of the lemma, if we exchange the role of $A$ with $B$, exchange $\sigma$ with $\inv\sigma$ and replace $\Phi_1$ with $\Psi_2$ and  $\Phi_2$ with $\Psi_1$, the new statement is symmetric to the statement of part 1, which we have already proved. 
   \qed
\end{proof}
\begin{corollary}\label{cor:Hamiltonian_graphs_evc}
    Let $G$ be a Hamiltonian graph and let $H$ be its Hamiltonian cycle. If $A$ and $B = \sigma (A)$ are vertex covers of $G$ then $\{ A,B\}$ forms an eternal cover class\footnote{Here we assume at most one guard per vertex.} of $G$.
\end{corollary}

The proof of Corollary~\ref{cor:Hamiltonian_graphs_evc} is straightforward. For defending attack on an edge $uv$ with one of its endpoints unoccupied, we can apply movements described in Lemma~\ref{lem:hamiltonian_2config_move}. If both $u$ and $v$ are occupied, we can swap the guards on $u$ and $v$ and remain in the same configuration.

We now give an eternal vertex cover class of Hamiltonian graphs using Corollary~\ref{cor:Hamiltonian_graphs_evc}, starting with any minimum vertex cover $S$ of  the graph $G$.  
If $\sigma(S)$ is also a vertex cover of $G$ then we can apply Corollary~\ref{cor:Hamiltonian_graphs_evc} and conclude that $\{S, \sigma(S)\}$ is an eternal vertex cover class of $G$.
 Now, suppose an edge $uv$ is not covered in $\sigma(S)$. 
 This means that neither of the vertices $u'=\inv\sigma(u)$ and $v'=\inv\sigma(v)$, which are respectively the predecessors of $u$ and $v$ in $H$, are in $S$. Since $u',v' \in \overline{S}$, by definition, $u =\sigma(u')$ and $v=\sigma(v')$ are in $\sigma(\overline{S})$.
Hence, the only edges which are  not covered in $\sigma(S)$ are the ones whose both endpoints are in $\sigma(\overline{S})$. Further, all edges of the cycle $H$ are covered by $\sigma(S)$. So, the edges not covered in $\sigma(S)$ are precisely the chords of $H$ whose both endpoints lie in $\sigma(\overline{S})$. This motivates the following definition.

\begin{definition}[Bad Chord]\label{def:bad_chord}
    Let $G$ be a Hamiltonian graph with $H$ being its Hamiltonian cycle. Let $S$ be a vertex cover of $G$ and $\sigma$ be the successor map given by $H$. An edge is called a bad chord if both its endpoints lie in $\sigma(\overline{S})$.
\end{definition}

 Since bad chords are the only edges not covered by $\sigma(S)$, it is sufficient to choose a set of vertices that covers all bad chords and add their $H$ predecessors to $S$ to get an extension $S'$ of $S$. Then $\sigma(S')$ will be a vertex cover of $G$. Further $\{S', \sigma(S')\}$ will be suitable to apply Corollary~\ref{cor:Hamiltonian_graphs_evc}.
\begin{definition}[Favorable extension]\label{def:fav_extension}
    Let $G$ be a Hamiltonian graph with $H$ being its Hamiltonian cycle. Let $S$ be a vertex cover of $G$ and $\sigma$ be the successor map given by $H$. Let $D$ be a vertex cover of the induced subgraph of $G$ on the vertex set $\sigma( \overline{S})$. The set $S \cup  \inv\sigma(D)$ is called an $H$-favorable extension of $S$. 
\end{definition}

 By Corollary~\ref{cor:Hamiltonian_graphs_evc} and our observations so far, we have the following theorem.
\begin{theorem}\label{thm:extend_evc_of_hamiltonian}
    Let $G$ be a Hamiltonian graph with $H$ being its Hamiltonian cycle. Let $S$ be a vertex cover of $G$ and $S'$ be an $H$-favorable extension of $S$. Then $\sigma(S')$ is a vertex cover of $G$. Consequently, the class $\mathcal{C}=\{ S',  \sigma(S') \}$ forms an eternal vertex cover class of $G$.
\end{theorem}

\begin{lemma}\label{lem:mvcofsig}
Let $G$ be a Hamiltonian graph with $H$ being its Hamiltonian cycle. Let $S$ be a vertex cover of $G$ such that $G[S]$ has exactly $k$  connected components. Then, 
the induced subgraph of $G$ on the vertex set $\sigma( \overline{S})$ has a vertex cover $D$ such that $|D| \le \max(0, |\overline{S}| - k)$. Further, given $H$ and $S$, such a set $D$ can be computed in linear time. 
\end{lemma}
\begin{proof}
Let $G_1=G[\sigma( \overline{S})]$.
Firstly, if $G_1$ has no edges, then we may choose $D=\emptyset$ and the statement holds trivially.  So, without loss of generality, assume that $G_1$ has at least one edge. This also means that $|\overline{S}| \ge 2$.

 Let $k$ be the number of connected components of $G[S]$. First, we claim that the number of connected components of $G_1$ is at least $k$. 
 For this, it suffices to show that every connected component of $G[S]$ contains a vertex of $G_1$, that is a vertex of $\sigma( \overline{S})$. Consider any component $X$ of $G[S]$. 
 If every vertex $v \in X$ has $\sigma^{-1}(v) \in S$, then $S=V(G)$, contradicting our assumption.  Hence, there exist a $v \in X$ such that  $u=\sigma^{-1}(v) \in \overline{S}$. Then $v \in \sigma( \overline{S})$. Thus, $G_1$ has at least $k$ connected components.  
 Now, we can get a vertex cover $D$ of $G_1$ of size at most $|V(G_1)|-k = |\sigma(\overline{S})| - k  = |\overline{S}|-k$, by excluding one vertex from each component of $G_1$. Thus gives, $|D| \le |\overline{S}|-k$, as required. Further, given $H$ and $S$, we can compute $G_1$ and its connected components in linear time. Computing $D$ by excluding one vertex from each connected component of $G_1$ can also be done in linear time.
 \qed
\end{proof}
From
Theorem~\ref{thm:extend_evc_of_hamiltonian} and Lemma~\ref{lem:mvcofsig}, we can derive the following. 
\begin{lemma}\label{lem:ham_evc<n-k}
Let $G$ be a Hamiltonian graph on $n$ vertices with $H$ being its Hamiltonian cycle. Let $S$ be a vertex cover of $G$ such that $G[S]$ has exactly $k$ components. Then, $\evc(G) \le \max(|S|, n-k)$. Further, given $H$ and $S$, an eternal vertex cover class  of $G$ of size at most $\max(|S|, n-k)$ and with exactly two configurations can be computed in linear time. 
 \end{lemma}
 \begin{proof}
 Let $D$ be a set as mentioned in Lemma~\ref{lem:mvcofsig}, with $|D| \le \max(0, |\overline{S}| - k)$. Since $|\inv\sigma(D)|=|D|$, the set $S^*=S~ \cup~ \inv\sigma(D)$ has size at most $\max(|S|, |S|+|\overline{S}|-k)=\max(|S|, n-k)$. Notice that by Definition~\ref{def:fav_extension}, $S^*$ is an $H-$favorable extension of $S$ and so we can apply Theorem~\ref{thm:extend_evc_of_hamiltonian} to conclude that $\mathcal{C}=\{S^*, \sigma(S^*)\}$ forms an eternal vertex cover class of $G$. This means $\evc(G) \leq |S^*| = \max(|S|,n-k)$. By Lemma~\ref{lem:mvcofsig}, given $H$ and $S$, the set $D$ can be computed in linear time. Now, from sets $H$, $S$ and $D$, we can construct an eternal vertex cover class $\mathcal{C}$ in linear time. 
 \qed
\end{proof}

\section{A tight upper bound for eternal vertex cover number of Hamiltonian graphs}
  In this section we combine the bound given by Lemma~\ref{lem:ham_evc<n-k} and another well known general bound for eternal vertex cover number to derive a  tight upper bound for eternal vertex cover number of Hamiltonian graphs.  

\begin{proposition}\label{prop:cvc}~\cite{Klostermeyer2009} 
Let $G$ be any graph and $S$ be a vertex cover of $G$ such that $G[S]$ has exactly $k$ components. Then,  $\evc(G) \le  |S|+k$.  
  \end{proposition}
 
\begin{theorem}\label{thm:hamil_approx}
    For any Hamiltonian graph $G$, $\evc(G) \le \frac{3}{2} \mvc(G)$. 
 \end{theorem}
 \begin{proof} 
Let $G$ be a Hamiltonian graph on $n$ vertices. 
 Let $S$ be a minimum vertex cover of $G$ such that $G[S]$ has exactly $k$ connected components. If $|S| \ge n-k$, then by Lemma~\ref{lem:ham_evc<n-k}, we get $\evc(G) \leq |S| =\mvc(G)$ and we are done. 
 
If $|S| < n-k$, by Lemma~\ref{lem:ham_evc<n-k} on $S$, we get $\evc(G) \leq n-k$. Since $G$ is Hamiltonian, we have $\mvc(G)  \geq \left\lceil\frac{n}{2}\right\rceil$ and so, $n \leq 2\mvc(G)$. Substituting into the earlier inequality, we get the following. $$\evc(G)\leq 2\mvc(G)-k$$
 By Proposition~\ref{prop:cvc}, we also get the following. $$\evc(G) \leq |S|+k = \mvc(G)+k$$
  Now adding both the inequalities  we get $2\evc(G) \leq 3 \mvc(G)$. Hence, $\evc(G) \leq \frac{3}{2}\mvc(G)$ as required.
  \qed
 \end{proof}
\subsection{Tightness of the bound}
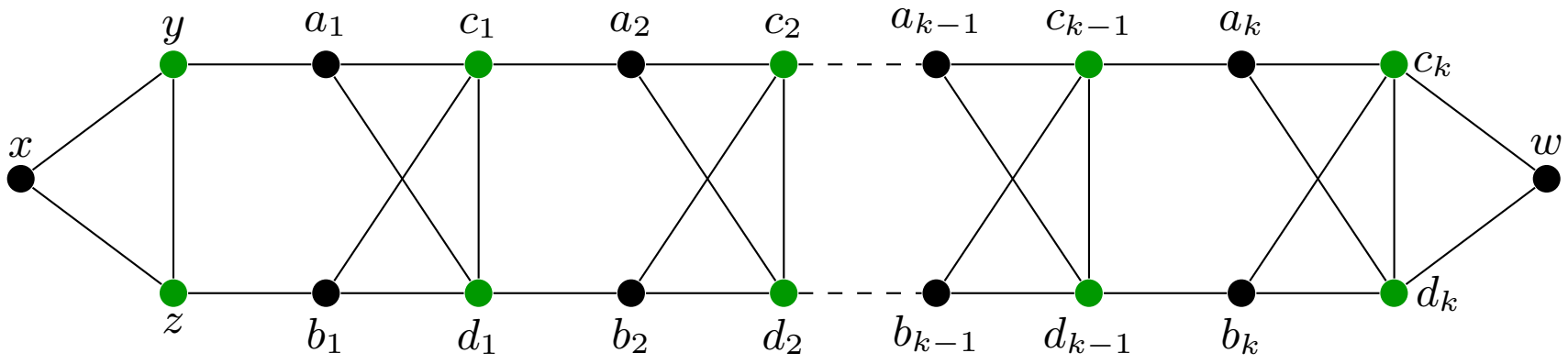
\begin{figure}[h]\label{fig:ham_lower_bound}
    \centering
\begin{tikzpicture}[scale=1.1,
    label distance= -0.1cm,
    every node/.style={circle,fill=black,inner sep=2pt}]

% Internal vertices
\node[label=above:$x$] (s1) at (-1, -0.75) {};

% Outer cycle vertices
\node[fill=green!60!black,label=above:$y$] (c1) at (0,0) {};
\node[fill=green!60!black,label=below:$z$] (d1) at (0,-1.5) {};

%UNit 1
\node[label=above:$a_1$] (a2) at (1,0) {};
\node[label=below:$b_1$] (b2) at (1,-1.5) {};
\node[fill=green!60!black,label=above:$c_1$] (c2) at (2,0) {};
\node[fill=green!60!black,label=below:$d_1$] (d2) at (2,-1.5) {};

%UNit 2
\node[label=above:$a_2$] (a3) at (3,0) {};
\node[label=below:$b_2$] (b3) at (3,-1.5) {};
\node[fill=green!60!black,label=above:$c_2$] (c3) at (4,0) {};
\node[fill=green!60!black,label=below:$d_2$] (d3) at (4,-1.5) {};

%UNit k-1
\node[label={[label distance=-0.25cm]above:$a_{k-1}$}] (ak-1) at (5,0) {};
\node[label={[label distance=-0.25cm]below:$b_{k-1}$}] (bk-1) at (5,-1.5) {};
\node[fill=green!60!black,label={[label distance=-0.25cm]above:$c_{k-1}$}] (ck-1) at (6,0) {};
\node[fill=green!60!black,label={[label distance=-0.25cm]below:$d_{k-1}$}] (dk-1) at (6,-1.5) {};

%end unit
\node[label=above:$a_{k}$] (ak) at (7,0) {};
\node[label=below:$b_{k}$] (bk) at (7,-1.5) {};
\node[fill=green!60!black,label=right:$d_k$] (dk) at (8,-1.5) {};

\node[fill=green!60!black,label=right:$c_k$] (ck) at (8,0) {};
\node[label=above:$w$] (sk) at (9, -0.75) {};

% Internal tree edges
\draw (s1)--(c1);
\draw (s1)--(d1);
\draw (c1)--(d1);

%end unit edges
\draw (ck)--(dk);
\draw (ck)--(sk);
\draw (dk)--(sk);
\draw (ak)--(ck);
\draw (ak)--(dk);
\draw (bk)--(ck);
\draw (bk)--(dk);
\draw (ck-1)--(ak);
\draw (dk-1)--(bk);

%unit 1 edges with connectin edges too
\draw (c1)--(a2);
\draw (d1)--(b2);

\draw (a2)--(c2);
\draw (a2)--(d2);
\draw (b2)--(c2);
\draw (b2)--(d2);
\draw (c2)--(d2);

%unit 1 edges with connectin edges too
\draw (c2)--(a3);
\draw (d2)--(b3);

\draw (a3)--(c3);
\draw (a3)--(d3);
\draw (b3)--(c3);
\draw (b3)--(d3);
\draw (c3)--(d3);

%unit k-1 edges with connectin edges too
\draw[dashed] (c3)--(ak-1);
\draw[dashed] (d3)--(bk-1);

\draw (ak-1)--(ck-1);
\draw (ak-1)--(dk-1);
\draw (bk-1)--(ck-1);
\draw (bk-1)--(dk-1);
\draw (ck-1)--(dk-1);

\end{tikzpicture}
\caption{The Hamiltonian graph $G_k$ is shown. Its unique minimum vertex cover of size $2(k+1)$ highlighted in green. For this graph, $\evc(G_k)=3(k+1)$.}
\end{figure}

We will describe an infinite family of Hamiltonian graphs $\mathcal{G}$ such that for all graphs $G_k \in \mathcal{G}$, $\evc(G_k)=\frac{3}{2}\mvc(G)$.  For each $k \ge 1$, $G_k$ has $4(k+1)$ vertices and $7k+5$ edges. 
Figure~\ref{fig:ham_lower_bound}, depicts the graph $G_k$. Formally, $V(G_k)=\bigcup_{1 \le i \le k}\{ a_i, b_i, c_i, d_i  \} \cup\{x, y, z, w\}$. The edge set of $G_k$ are as follows. 
The vertices $x, y, z$ induce a triangle. 
For each $1\le i \le k$, the induced subgraph of $G$ on $\{a_i,b_i,c_i,d_i\}$ will be denoted as $U_i$ and it has all possible edges, except $(a_i, b_i)$. For each $1 \le i < k$, there are exactly two edges between $U_i$ and $U_{i+1}$ and they are $(c_i, a_{i+1})$ and $(d_i, b_{i+1})$.  The remaining edges are $(y, a_1), (z, b_1), (w, c_k), (w, d_k)$.

It is easy to verify the following. 
\begin{observation}\label{obs:mvc_g_k}
 $\mvc(G_k)=2(k+1)$ and the unique vertex cover of $G_k$ is given by $S=\bigcup_{1\le i\le k}\{c_i, d_i\} \cup \{y, z\}$. 
\end{observation}
By Theorem~\ref{thm:hamil_approx}, we also get the following.
\begin{observation}\label{obs:evc_ub_g_k}
$\evc(G_k)\leq 3(k+1)$.
\end{observation}
Next, we will show that $\evc(G_k) \ge 3(k+1)$. For any subset of vertices $X \subseteq V(G_k)$ and an eternal vertex cover configuration $A$ of $G_k$, let 
$\eta_A(X)$ denote the number of guards on $X$ in configuration $A$. 

 The following claim is the key to proving the lower bound.
\begin{claim}
Let $k \ge 1$. For any $0 \le i \le k$, suppose $L_i$ is the induced subgraph of $G_k$ on the vertex set $\{x,y,z\} \cup \bigcup_{1 \leq j\leq i}\{a_j,b_j,c_j,d_j\}$. In any eternal vertex cover configuration $A$ of $G_k$,  $\eta_A(V(L_i)) \ge 3i+2$. 
\end{claim}
\begin{proof}
 We prove this by induction on $i$. 
 For $i =0$,  the graph $L_0$ is the triangle on $x, y, z$ and so, for any eternal vertex cover configuration $A$ of $G_k$, we need $\eta_A(V(L_0)) \ge 2$. This proves the base case. For the induction hypothesis, suppose the statement holds for $i=q$, where $0\le q <k$.  
 That is, for every eternal vertex cover configuration $A$ of $G_k$, we have $\eta_A(V(L_q)) \ge 3q+2$.
 
For the induction step, consider $i=q+1$. Let $A$ be any eternal vertex cover configuration of $G_k$. To complete the proof, it suffices to show that $\eta_A(V(L_{q+1})) \ge 3(q+1)+2$.
So, if $\eta_A(V(L_{q})) \ge 3q+3$ or if there are more than two guards on $U_{q+1}$ in $A$, we get $\eta_A(V(L_{q+1})) \ge 3(q+1)+2$ as required. Hence, from now on, us assume $\eta_A(V(L_{q})) <= 3q+2$ and $U_{q+1}$ has exactly two guards in configuration $A$.
Since unique minimum vertex cover of $U_{q+1}$ is $\{c_{q+1}, d_{q+1}\}$, this implies that there are no guards on $a_{q+1}$ and $b_{q+1}$ in configuration $A$.
Let $v$ be the unique vertex of $L_q$ that is adjacent to $a_{q+1}$. 
Now, consider an attack on the edge $(v,a_{q+1})$. This will force a guard to move from $v$ to $a_{q+1}$. Since $b_{q+1}$ is not occupied in $A$, no guard can move to $L_q$ from a vertex outside $L_q$. Hence, in the resultant configuration, say $B$, the number of guards on $L_q$ will be one less than that in $A$. Thus, $\eta_B(V(L_{q})) < \eta_A(V(L_{q})) <= 3q+2$. 
But, this cannot happen, because it will contradict the induction hypothesis for configuration $B$. This completes the proof of the claim.
\qed
\end{proof}

In any eternal vertex cover class of $G_k$, there must be a configuration $A$ that has a guard on the vertex $w$. Counting this guard and using the above claim, we will get $\eta_A(V(G_k)) \ge 3k+3$. This implies $\evc(G_k) \ge 3k+3$. Now, using Observation~\ref{obs:mvc_g_k} and Observation~\ref{obs:evc_ub_g_k}, we can conclude the following. 
\begin{lemma}
For each $k \ge 1$, $\evc(G_k) = 3(k+1) = \frac{3}{2} \mvc(G_k)$.  
\end{lemma}
This shows that the bound given by Theorem~\ref{thm:hamil_approx} is tight. 
For any graph $G$, let $tw(G)$ and $pw(G)$ respectively denotes the treewidth and pathwidth of $G$.
\begin{lemma}\label{lem:tw_gk}
For each $k\ge 1$, $pw(G_k)=tw(G_k)=3$.
\end{lemma}
\begin{proof}
 Since a path decomposition is a also a tree decomposition, $tw(G_k) \le pw(G_k)$. Hence, to prove the lemma, it suffices to show that $pw(G_k)\le 3$ and $tw(G_k) \ge 3$.

We first define a path decomposition of $G_k$ so that each bag in the decomposition contains at most four vertices. Let $B_0=\{x, y, z\}$, $B_{1}=\{y, z, a_1, b_1\}$, $B_{2k}=\{a_k, b_k, c_k, d_k\}$, $B_{2k+1}=\{c_k, d_k, w\}$ and for each $1 \le j <=k-1$, let $B_{2j}=\{a_i, b_i, c_i, d_i\}$ and $B_{2j+1}=\{ c_i, d_i, a_{i+1}, b_{i+1}\}$. It is easy to verify that $\{B_i \mid 0 \le i \le 2k+1\}$ is a width three path decomposition of $G_k$.  Hence, $tw(G_k) \le pw(G_k)\le 3$.

Now, let $H$ be the induced subgraph of $G_k$ on vertex set $\{y, z, a_1, b_1, c_1, d_1 \}$. It is not difficult to see that any tree decomposition of $H$ will include a bag of size at least $4$. Hence $tw(H) \ge 3$. Since treewidth is monotone, this also shows $tw(G_k) \ge 3$. Hence, $tw(G_k)=3$. 
\qed
\end{proof}

In summary, we have the following theorem. 
\begin{theorem}
    There is an infinite family of treewidth three Hamiltonian graphs   $\mathcal{G}$ such that the vertex cover number of graphs in $\mathcal{G}$ is unbounded and for every $G \in \mathcal{G}$,  $\evc(G) = \frac{3}{2}\mvc(G)$.
\end{theorem}
This shows that the upper bound obtained for Hamiltonian graphs in Theorem~\ref{thm:hamil_approx} is tight and the tightness remains even when we restrict to Hamiltonian graphs of treewidth at most three. 
\subsection{ Algorithmic consequences}
In this section, we elaborate on some algorithmic consequences of Theorem~\ref{thm:extend_evc_of_hamiltonian} and Theorem~\ref{thm:hamil_approx}. First, let us derive the hardness of the eternal vertex cover problem for Hamiltonian graphs.
\begin{theorem}
   Computing an eternal vertex cover number of Hamiltonian graphs is in NP-hard and has same approximation hardness as the general vertex cover problem. 
 \end{theorem}
\begin{proof}
   The vertex cover problem on Hamiltonian graphs is NP-hard~\cite{FLEISCHNER20102742} and has the same approximation hardness as that of the general vertex cover problem~\cite{CHLEBIK2008292}.  
    We show that the polynomial time reduction by 
    Paul and Pandey~\cite{PAUL2025ECVC}  from the vertex cover problem on Hamiltonian graphs to the eternal connected vertex cover problem on Hamiltonian graphs suits our purpose as well. For any instance $(G,k)$ of the vertex cover problem on Hamiltonian graphs where $G$ is a non-complete graph on at least $3$ vertices, they defined an instance $(G^*,k^*)$ of the eternal connected vertex cover problem on Hamiltonian graphs in such a way that $k^*=k+3$ and $G^*$ is a supergraph of $G$ with $V(G^*)=V(G) \cup \{x,y,z\}$, and  $E(G^*)= E(G) \cup \{((a,b) \mid a \in \{x,y\}, b \in V(G)\} \cup \{(x,z),(y.z)\}$.  It follows from the construction that $G^*$ is Hamiltonian and $\mvc(G)^*=\mvc(G)+2$~\cite{PAUL2025ECVC}. Moreover, every minimum vertex cover of $G^*$ will contain both $x$ and $y$ and so, $S$ is a minimum vertex cover of $G$ if and only if $S \cup \{x, y\}$ forms a minimum vertex cover of $G^*$~\cite{PAUL2025ECVC}.

    Next, we show that $\evc(G^*)=\mvc(G)+3$. Suppose $S$ is a minimum vertex cover of $G$. Then $S \cup \{x,y\}$ forms a connected vertex cover of $G^*$ of size $|S|+2$. Using a well known result~\cite{Klostermeyer2009} that eternal vertex cover number of a graphs is at most one more than its connected vertex cover number, we can conclude that $\evc(G^*) \leq |S|+3$.  Hence, if show $\evc(G) > |S|+2$, that suffices to establish $\evc(G)=|S|+3$. For contradiction, suppose $\evc(G^*)= |S|+2$. Let $\mathcal{C}^*$ be one such class of configurations of size $|S|+2$. Now, as mentioned earlier, $\mvc(G^*)=|S|+2$, and hence, every configuration of $\mathcal{C}^*$ must be a minimum vertex cover of $G^*$ and each of them contains both $x$ and $y$. 
    Now, there must exist a configuration $C$ in $C^*$ which contains the vertex $z$. But then $|C|$ would be at least $|S|+3$, which contradicts our assumption. This shows that $\mvc(G) \leq k$ if and only if $\evc(G^*) \leq k+3$. Hence the construction works as a polynomial time reduction from vertex cover problem on Hamiltonian graphs to the eternal vertex cover problem on Hamiltonian graphs. Further, since there is only an additive gap of $2$ between $\mvc(G)$ and $\mvc(G^*)$, the hardness result also follows. 
    \qed
 \end{proof}
Now, let us revisit the proof of Theorem~\ref{thm:hamil_approx} and analyze time complexity of obtaining a description of an eternal vertex cover class as per the theorem. 
  In the proof of Theorem~\ref{thm:hamil_approx}, we chose $S$  to be a minimum vertex cover of $G$ and then used two ways to construct eternal vertex covers of $G$. The former by using Lemma~\ref{lem:ham_evc<n-k} and the latter by using  Proposition~\ref{prop:cvc}. By Lemma~\ref{lem:ham_evc<n-k}, the former can be done in linear time, from $S$ and a Hamiltonian cycle $H$ of $G$. In fact,  the description of an eternal vertex cover class as promised by Proposition~\ref{prop:cvc} can also be derived in linear time. We will first compute a superset $S' \supseteq S$ such that $G[S'] $ is connected and $|S'| \le |S|+k-1$. This can be easily done in linear time, using $S$. An eternal vertex cover class that achieves the bound in Proposition~\ref{prop:cvc} is then defined~\cite{Klostermeyer2009} as $\mathcal{C}=\{S' \cup \{i \} \mid  i \in \overline{S'}\}$. Notice that each configuration of this class has size at most $|S|+k$. Further, to describe this class, we need to only specify $S'$. This leads to the following observation.
 \begin{observation}\label{obs:linear_time_3by2}
     Let $G$ be any Hamiltonian graph. Given a Hamiltonian cycle $H$ and a minimum vertex cover $S$ of $G$, the description of an eternal vertex cover class of $G$ of size at most $\frac{3}{2}\mvc(G)$ can be constructed in linear time. 
 \end{observation}
 The following is a famous result known for bounded treewidth graphs.
\begin{proposition}\label{prop:bounded_tw_basic}\cite{ARNBORG198911,bodlaender1988dynamic,Bodleander1996}
 For the class of bounded treewidth graphs, there are  linear time algorithms for computing a minimum vertex cover and a Hamiltonian cycle in the input graph, if one exists. 
 \end{proposition}
 From Observation~\ref{obs:linear_time_3by2} and the above proposition, the following theorem is immediate. 
\begin{theorem}\label{thm:treewidth_bounded}
For any bounded treewidth Hamiltonian graph $G$, the description of an eternal vertex cover class of size at most $\frac{3}{2}\mvc(G)$ can be computed in linear time. Consequently, there is a linear time $\frac{3}{2}$ factor approximation algorithm for computing $\evc(G)$. 
\end{theorem} 
\begin{remark}
Graph families such as Halin graphs and biconnected outerplanar graphs are Hamiltonian~\cite{syslo1983,SYSLO197947} and their treewidth is bounded by $3$ and $2$~\cite{Bodlaender93} respectively. Hence, for these families the above theorem is applicable.  
\end{remark}

 From Observation~\ref{obs:linear_time_3by2}, we also get the following generalization of Theorem~\ref{thm:treewidth_bounded}.
\begin{theorem}\label{thm:hamil_algo_conseq} Let $k\ge 1$ be any constant.  
 Let $\mathcal{G}$ be a subclass of Hamiltonian graphs such that minimum vertex cover  computation is
 possible in  $O(n^k)$ time for the graphs of class $\mathcal{G}$. Then, there is a $\frac{3}{2}$ factor approximation algorithm for computing eternal vertex cover number of graphs in $\mathcal{G}$ that works in $O(n^k)$ time.
\end{theorem}
 
 \begin{proof} 
  Let $\mathcal{G}$ be a subclass of Hamiltonian graphs, satisfying the assumptions of the theorem and suppose $G \in \mathcal{G}$. By 
Theorem~\ref{thm:hamil_approx}, we have $\evc(G) \le \frac{3}{2} \mvc(G)$. Since $\mvc(G)$ is computable is computable in $O(n^k)$ time, the result follows. 
\qed
 \end{proof}

\section{Eternal vertex cover number of Halin graphs}
\subsection{A $\frac{4}{3}$ approximation algorithm for Halin graphs}
In a recent work~\cite{bgsevchalin}, it was shown that for any Halin graph $G$, $\evc(G) \le \frac{3}{2}\mvc(G)$. In this section, we improve this bound to $\frac{4}{3}\mvc(G)$ by combining the technique used in Theorem~\ref{thm:extend_evc_of_hamiltonian} with the technique used in the prior work. 

 The following is a well known result shown by Eppstein~\cite{Eppstein2016}.
\begin{proposition}~\cite[Theorem. 4]{Eppstein2016}\label{prop:halin_is_hamiltonian}
 Every Halin graph $G$ is Hamiltonian and a Hamiltonian cycle $H$ of $G$ can be computed in linear time.     
\end{proposition}

Consider any Halin graph $G$ on $n$ vertices. $G$ can be viewed as a union of its underlying tree $T$ and the cycle $C$ induced on the leaves of $T$. Let $|V(C)|=l$ and $t=n-l$, be the number of internal vertices of $T$. Let $H$ be a Hamiltonian cycle of $G$. For the rest of this section, we use the notation introduced above. 

It is easy to see that the total number of edges in $G$ is $n-1+l$. Also, the number of edges of its Hamiltonian cycle is $n$. Using this, we get the following observation.

\begin{observation}\label{obs:chordsinHalin}
   The number of chords of $H$ is $l-1$.
\end{observation}

Recall the definition of a bad chord. We now give a bound on the number of bad chords with respect to a vertex cover of a Halin graph.

\begin{lemma}\label{lem:bad_chord_bound}
    Let $S$ be a vertex cover of $G$. The number of bad chords of $H$ with respect to $S$ is at most $|S|-t-1$. 
\end{lemma}
\begin{proof}
       Let $uv$ be a bad chord of $H$ with respect to $S$. By the definition of a bad chords, both $u,v$ must be in $\sigma(\overline{S})$. This implies $\inv\sigma(u)$ and $\inv\sigma(v)$ are in $\overline{S}$, 
       which in turn implies that $u,v \in S$.
        So, any edge in $G$ that is adjacent to a vertex in  $\overline{S}$ is not a bad chord. 
        Now, since $G$ is Halin, the degree of any vertex is at least three. 
        So, there is at least one chord of $H$ incident to every vertex, in particular to every vertex in $\overline{S}$. 
       Notice that since $\overline{S}$ is an independent set, no chord has both endpoints in $\overline{S}$. Hence, there are at least $|\overline{S}|$ chords that cannot be bad chords. Further, by Observation~\ref{obs:chordsinHalin}, $H$ has exactly $l-1$ chords. Therefore, number of bad chords is at most $(l-1)-|\overline{S}|=(l-1)-(n-|S|)=|S|-(n-l)-1=|S|-t-1$. 
\qed
\end{proof}

\begin{lemma}\label{lem:4_3_1_bound}
    For any Halin graph $G$, in linear time we can get an eternal vertex cover class of $G$ of size at most $2\mvc(G) -t-1$ and having just two configurations.
\end{lemma}

\begin{proof}
Let $S$ be a minimum vertex cover of $G$ and $S'$ be an $H$-favorable extension of $S$. Then, by Theorem~\ref{thm:extend_evc_of_hamiltonian}, the class $\mathcal{C}=\{ S',  \sigma(S') \}$ forms an eternal vertex cover class of $G$. 

We will show how to derive an $S'$ satisfying $|S'| \le 2|S|-t-1$. 
Let $G'$ be the subgraph of $G$ induced on the vertex set $\sigma(\overline{S})$.
By Definition~\ref{def:fav_extension}, $S'$ is of the form $S'=S\cup \inv\sigma(D)$, where $D$ is a vertex cover of $G'$. 
By Definition~\ref{def:bad_chord}, the bad chords are precisely the edges of $G'$. Therefore, by Lemma~\ref{lem:bad_chord_bound}, $ |E(G')| \le |S|-t-1$. It follows that by picking one endpoint of each edge of $G'$, we can form a vertex cover $D$ of $G'$ satisfying $|D| \le |S|-t-1$. Now, from $D$, we can derive $S'=S  \cup \inv\sigma( D)$  with $S' \le 2|S|-t-1$. 

Now, it remains to show that the computation of $\mathcal{C}$ can be done in linear time. 
Since $G$ is a Halin graph, a minimum vertex cover $S$ of $G$
can be computed in linear time~\cite{bodlaender1988dynamic}.
Further, as mentioned in Proposition~\ref{prop:halin_is_hamiltonian}, a Hamiltonian cycle  $H$ of $G$ can also be computed in linear time. Now, from $H$ and $S$, computing a set $D$ as per the description above can also be done in linear time. Using these, computing $S'$ and $\sigma(S')$  also takes only linear time.
Thus, the computation of $\mathcal{C}$ can be done in linear time. 
\qed
\end{proof}

In a recent work on eternal vertex cover of Halin graphs~\cite{bgsevchalin}, the construction of a two configuration eternal vertex cover class for Halin graphs of size at most $t + \left\lceil \frac{l}{2} \right\rceil$ is given. 
The result is stated below.
  
    \begin{proposition}
\label{prop:4_3_2_bound}\cite{bgsevchalin}
        For a given Halin graph $G$,  an eternal vertex cover class $\mathcal{C}=\{C_1, C_2\}$ of $G$ of size $t +\left\lceil\frac{l}{2}\right\rceil$ can be computed in linear time.
   \end{proposition}

Combining Lemma~\ref{lem:4_3_1_bound} and Proposition~\ref{prop:4_3_2_bound}, we will now derive our main theorem. 

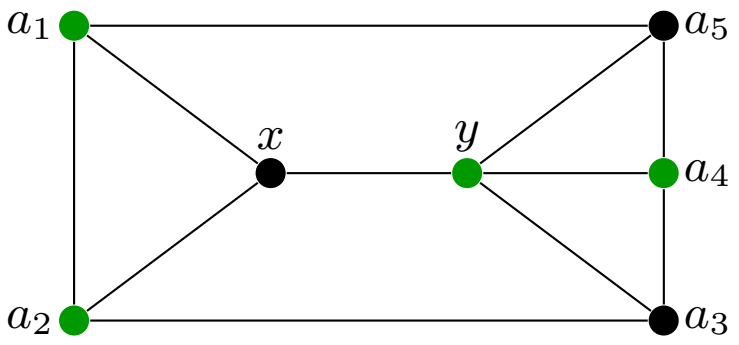
\begin{figure}[h]
    \centering
\begin{tikzpicture}[scale=1.3,
    label distance= -0.1cm,
    every node/.style={circle,fill=black,inner sep=2pt}]

% Internal vertices
\node[label=above:$x$] (x) at (1, -0.75) {};
\node[fill=green!60!black,label=above:$y$] (y) at (2, -0.75) {};

% Outer cycle vertices
\node[fill=green!60!black,label=left:$a_1$] (a1) at (0,0) {};
\node[fill=green!60!black,label=left:$a_2$] (a2) at (0,-1.5) {};
\node[label=right:$a_3$] (a3) at (3,-1.5) {};
\node[fill=green!60!black,label=right:$a_4$] (a4) at (3,-0.75) {};
\node[label=right:$a_5$] (a5) at (3,0) {};

% Internal tree edges
\draw (x)--(y);
\draw (x)--(a1);
\draw (x)--(a2);

\draw (y)--(a3);
\draw (y)--(a4);
\draw (y)--(a5);

% Outer cycle edges
\draw (a1)--(a2);
\draw (a2)--(a3);
\draw (a3)--(a4);
\draw (a4)--(a5);
\draw (a5)--(a1);

\end{tikzpicture}
\caption{A Halin graph on seven vertices with its unique minimum vertex cover of size $4$ highlighted in green. The eternal vertex cover number of this graph is $5$.}

\label{fig:halin7}
\end{figure}

\begin{theorem}\label{thm:4_3_halin_graphs}
    For any Halin graph $G$, an eternal vertex cover class $\mathcal{C}=\{C_1, C_2\}$ of size at most $\frac{4}{3} \mvc(G)$ can be computed in linear time.
\end{theorem}
\begin{proof}

By using the better option among the eternal vertex cover classes given by Lemma~\ref{lem:4_3_1_bound} and Proposition~\ref{prop:4_3_2_bound}, in linear time we can get 
 an eternal vertex cover class $\mathcal{C}$ of $G$ with two configurations of size $k$, where $k \le \min(  2\mvc(G)-t-1, t +\left\lceil\frac{l}{2}\right\rceil)$. 

 From the first term of the minimum, we get
\begin{equation}\label{eq:1}
        k \leq 2\mvc(G) -t-1
    \end{equation}
    
 The second term in the minimum gives, $2k \leq 2 \big(t + \left\lceil\frac{l}{2}\right\rceil\big) \leq 2t+l+1 = n+t+1$. Since $G$ is Hamiltonian, $\mvc(G) \geq \left\lceil\frac{n}{2}\right\rceil$, this gives 
   \begin{equation}\label{eq:2}
        2k \leq  2\mvc(G) +t+1
    \end{equation}
 Now adding Equations~\ref{eq:1} and~\ref{eq:2}, we get $3k \leq 4\mvc(G)$. Hence, $k \leq \frac{4}{3}mvc(G)$, as required.
 \qed
\end{proof}
We do not know whether the upper bound given by Theorem~\ref{thm:4_3_halin_graphs} is tight. However, there are some Halin graphs (see Figure~\ref{fig:halin7}) for which $\frac{\evc(G)}{\mvc(G)} =\frac{5}{4}$. 

\subsection{Halin graphs that need unbounded number of configurations for defense using optimal number of guards}
The eternal vertex cover class for Halin graphs obtained using Theorem~\ref{thm:4_3_halin_graphs} requires just two configurations for defense. But, the number of guards required could be as bad as $\frac{4}{3} \evc(G)$. 
An interesting question to ask is whether every Halin graph $G$ has a successful defense strategy using only constant number of configurations and using only $\evc(G)$ guards. 
We demonstrate a subfamily of Halin graphs which answers this question in the negative. We will show that for graphs in this family, for a successful defense using $\evc(G)$ guards, the minimum number of configurations required will be linear in the size of the graph.  

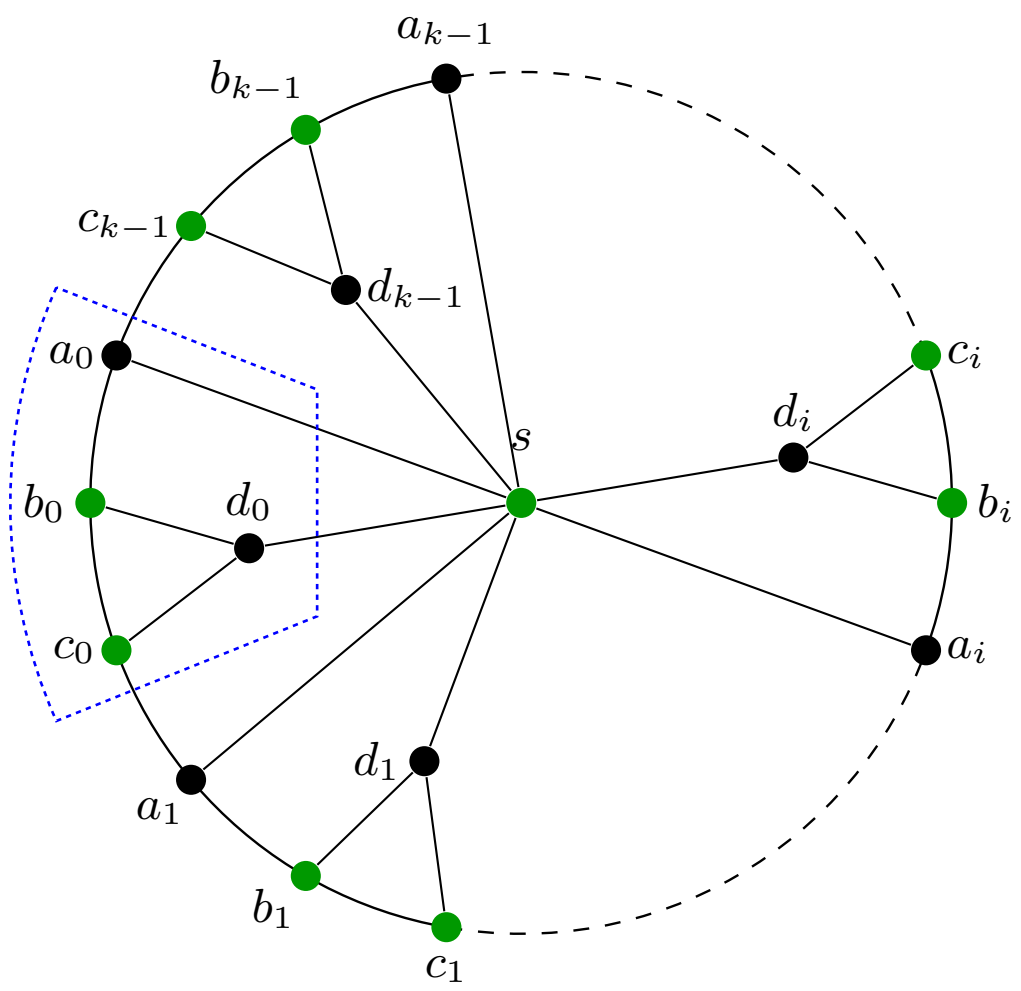
\begin{figure}[h]
\centering
\begin{tikzpicture}[scale=1.5,
    label distance= -0.1cm,
    every node/.style={circle,fill=black,inner sep=2pt}]
% Keep the same drawing dimensions as the first picture
%\path[use as bounding box] (-2.8,-3.05) rectangle (2.8,2.65);

% Outer cycle

\draw[line width=.45pt]
    (-0.330,1.871) %c16
    arc[start angle=100, end angle=260, radius=1.9];

\draw[dashed,line width=.45pt]
    (-0.330,-1.871) %c6
    arc[start angle=260, end angle=340, radius=1.9];

\draw[line width=.45pt]
    (1.785,-0.650) %(c10)
    arc[start angle=340, end angle=380, radius=1.9];

\draw[dashed,line width=.45pt]
    (1.785,0.650) %(c12)
    arc[start angle=380, end angle=460, radius=1.9];

% Chord uv
%\draw[line width=.45pt] (-1.9,0)--(1.9,0);

\node[fill=green!60!black,label={[label distance=3pt]above:$s$}] (s) at (0,0) {};

% Vertices of the outer cycle
% Green vertices carry guards
\node[fill=green!60!black,label=left:$b_0$] (c2) at (-1.900,0) {};
\node[fill=green!60!black,label=left:$c_0$] (c3) at (-1.785,-0.650) {};
\node[ label= below left:$a_1$] (c4) at (-1.456,-1.221) {};
\node[fill=green!60!black,label= below left:$b_1$] (c5) at (-0.950,-1.645) {};
\node[fill=green!60!black,label= below:$c_1$] (c6) at (-0.330,-1.871) {};
\node[label= right:$a_i$] (c10) at (1.785,-0.650) {};
\node[fill=green!60!black,label= right:$b_i$] (c11) at (1.900,0) {};
\node[fill=green!60!black, label = right:$c_i$] (c12) at (1.785,0.650) {};
\node[label={[label distance=-0.25cm]above: $a_{k-1}$}] (c16) at (-0.330,1.871) {};
\node[fill=green!60!black, label=above left:$b_{k-1}$] (c17) at (-0.950,1.645) {};
\node[fill=green!60!black,label=left:$c_{k-1}$] (c18) at (-1.456,1.221) {};
\node[label= left:$a_0$] (c1) at (-1.785,0.650) {};

%inbetween vertices -.7 -.2  
\node[label= above: $d_0$] (b1) at (-1.200,-0.2) {};
\node[label= left: $d_1$] (b2) at (-0.427,-1.139) {};

\node[label= above: $d_i$] (b4) at (1.200,0.2) {};
\node[label=right:$d_{k-1}$] (b6) at (-0.773,0.939) {};

%\draw[line width=.45pt] (0,0) circle (1.9);

\draw[] (c1)--(s);
\draw[] (c2)--(b1);
\draw[] (c3)--(b1);
\draw[] (b1)--(s);

% Second unit
\draw[] (c4)--(s);
\draw[] (c5)--(b2);
\draw[] (c6)--(b2);
\draw[] (b2)--(s);

% Fourth unit
\draw[] (c10)--(s);
\draw[] (c11)--(b4);
\draw[] (c12)--(b4);
\draw[] (b4)--(s);

% Sixth unit
\draw[] (c16)--(s);
\draw[] (c17)--(b6);
\draw[] (c18)--(b6);
\draw[] (b6)--(s);

%unit marking
% Blue dashed outline around the first unit
\draw[blue, dashed, line width=.5pt, dash pattern=on 1pt off 1pt]
    (-2.05,0.95)
    arc[start angle=156, end angle=204, radius=2.35]
    -- (-0.9,-0.5)
    -- (-0.9,0.5)
    -- cycle;

\end{tikzpicture}
\caption{The graph $G_k$ is shown. The unique minimum vertex cover of $G_k$ is marked in green. The blue dotted line encircles  one unit of the graph.}
\label{fig:unbounded_configs_halin}
\end{figure}

For each $k \ge 4$, we define a graph $G_k$ that belongs to this family, with $|V(G)|=4k+1$. 
The graph $G_k$ consists of a central vertex $s$ and $k$ units each with $4$ vertices. For each $0 \le i \le k-1$, $i^{th}$ unit $U_i$ has vertices $a_i, b_i, c_i$ and $d_i$ and its edges are $(a_i,b_i)$, $(b_i,c_i)$, $(b_i,d_i)$ and $(c_i,d_i)$. For each $0 \le i \le k-1$, the only edge between units $U_i$ and $U_{i+1}$ is $(c_{i},a_{i+1})$, where $i+1$ is taken modulo $k$. Additionally, between $s$ and $U_i$, the edges are $(s,a_i)$ and $(s,d_i)$. The graph $G_k$ is shown in Figure~\ref{fig:unbounded_configs_halin}. 
Consider any vertex cover of $S$ of $G. $
Each unit requires at least two vertices of the triangle $b_i c_i d_i$ to be in $S$. Additionally, there are edges incident at the vertex $s$ to be covered. From this we have the following easy observation. 
\begin{observation}
    $\mvc(G_k) =2k+1$ and $S = \{s\} \cup \bigcup_{i=0}^{k-1}\{b_i, c_i\}$ is the unique minimum vertex cover of $G_k$.  
\end{observation}
Since the set $S$ defined above is the unique minimum vertex cover of $G_k$ and the attacks on edges incident on the vertex $s$ cannot be defended by remaining in $S$, it is easy to see that $\evc(G_k) > \mvc(G_k)$. So, we have $\evc(G_k) \ge 2k+2$.  
In the following claim, we prove that indeed $evc(G_k)=2k+2$ and any optimal eternal vertex cover class will need at least $k$ configurations.

\input{unbounded_configurations_Halin_class}
\usetikzlibrary{arrows.meta}
\usetikzlibrary{calc}

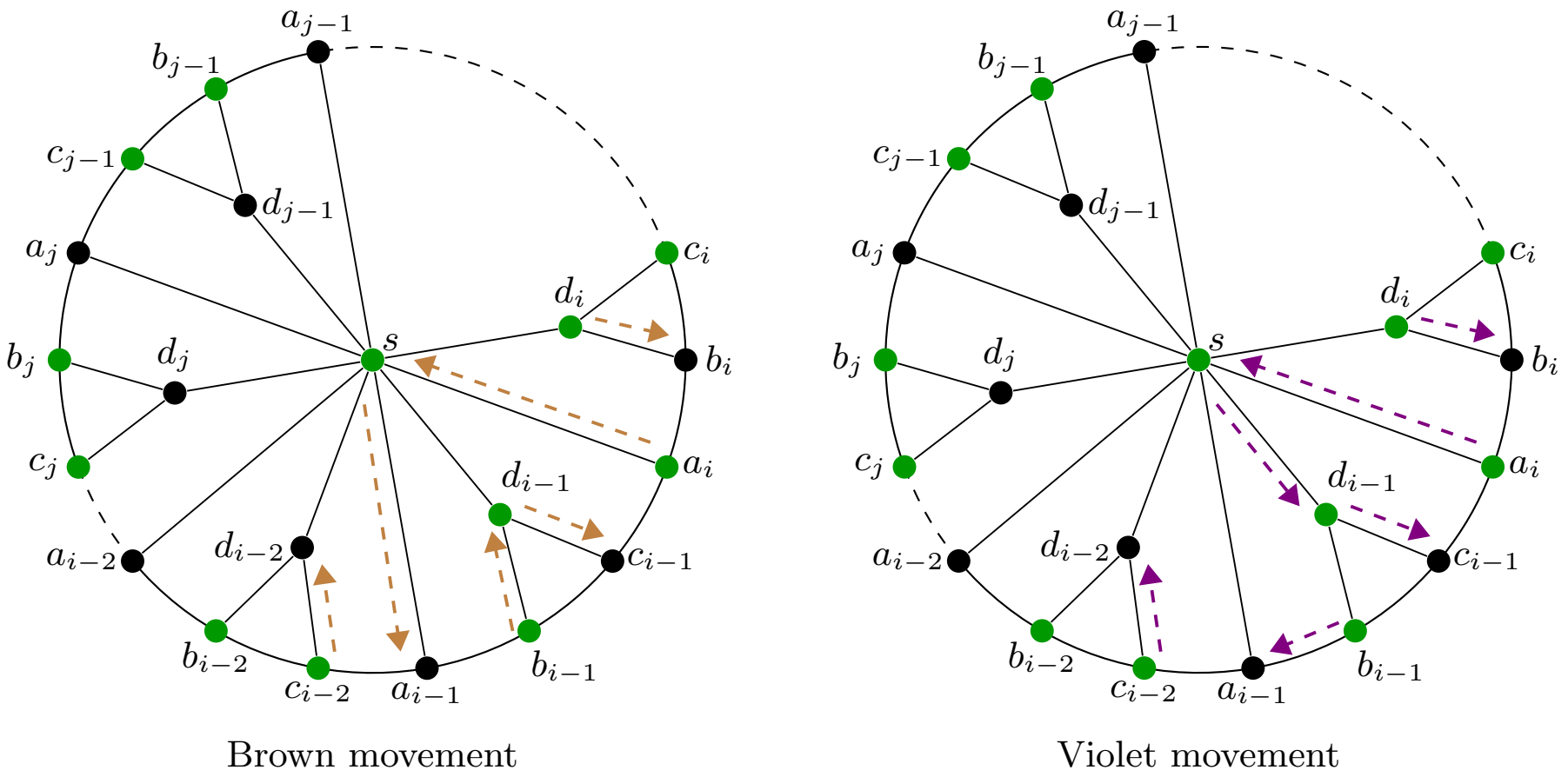
\begin{figure}[h]

\resizebox{\linewidth}{!}{%
\footnotesize
% third minipage %%%%%%%%%%%%%%%%%%%%%%%%%%%%%%%%%%%%%%%%%%%%% 111111
\begin{minipage}[c]{6.5cm}
   \centering 
\begin{tikzpicture}[scale=1.4,
    label distance= -0.1cm,
    every node/.style={circle,fill=black,inner sep=2pt}]

%circle edges
\draw[line width=.45pt]
    (-0.330,1.871)
    arc[start angle=100, end angle=200, radius=1.9];
\draw[dashed,line width=.45pt]
    (-1.785,-0.650)
    arc[start angle=200, end angle=220, radius=1.9];
\draw[line width=.45pt]
    (-1.456,-1.221)
    arc[start angle=220, end angle=380, radius=1.9];
\draw[dashed,line width=.45pt]
    (1.785,0.650)
    arc[start angle=380, end angle=460, radius=1.9];

\node[fill=green!60!black,label=above right:$s$] (s) at (0,0) {};
% Vertices of the outer cycle
% Green vertices carry guards
\node[fill=green!60!black,label=left:$b_j$] (c2) at (-1.900,0) {};
\node[fill=green!60!black,label=left:$c_j$] (c3) at (-1.785,-0.650) {};
\node[ label= left:$a_{i-2}$] (c4) at (-1.456,-1.221) {};
\node[fill=green!60!black,label={[label distance= -0.3cm] below:$b_{i-2}$}] (c5) at (-0.950,-1.645) {};
\node[fill=green!60!black,label={[label distance= -0.3cm] below:$c_{i-2}$}] (c6) at (-0.330,-1.871) {};
\node[label={[label distance= -0.3cm] below:$a_{i-1}$}] (c7) at (0.330,-1.871) {};
\node[fill=green!60!black,label=below right:$b_{i-1}$] (c8) at (0.950,-1.645) {};
\node[label= right:$c_{i-1}$] (c9) at (1.456,-1.221) {};
\node[fill=green!60!black,label= right:$a_i$] (c10) at (1.785,-0.650) {};
\node[label= right:$b_i$] (c11) at (1.900,0) {};
\node[fill=green!60!black, label = right:$c_i$] (c12) at (1.785,0.650) {};
\node[label={ [label distance=-0.3 cm] above:$a_{j-1}$ } ] (c16) at (-0.330,1.871) {};
\node[fill=green!60!black,label={[label distance=-0.2cm]above left:$b_{j-1}$}] (c17) at (-0.950,1.645) {};
\node[fill=green!60!black,label= left:$c_{j-1}$] (c18) at (-1.456,1.221) {};
\node[label= left:$a_j$] (c1) at (-1.785,0.650) {};

%inbetween vertices -.7 -.2  
\node[label= above: $d_j$] (b1) at (-1.200,-0.2) {};
\node[fill=green!60!black,label=above right:$d_{i-1}$] (b3) at (0.773,-0.939) {};
\node[fill=green!60!black,label= above: $d_i$] (b4) at (1.200,0.2) {};
\node[label= right:$d_{j-1}$] (b6) at (-0.773,0.939) {};
\node[label= left: $d_{i-2}$] (b2) at (-0.427,-1.139) {};
%\draw[line width=.45pt] (0,0) circle (1.9);

\draw[] (c1)--(s);
\draw[] (c2)--(b1);
\draw[] (c3)--(b1);
\draw[] (b1)--(s);

% Second unit i-2 unit
\draw[] (c4)--(s);
\draw[] (c5)--(b2);
\draw[] (c6)--(b2);
\draw[] (b2)--(s);

% Second unit
\draw[] (c7)--(s);
\draw[] (c8)--(b3);
\draw[] (c9)--(b3);
\draw[] (b3)--(s);

% Fourth unit
\draw[] (c10)--(s);
\draw[] (c11)--(b4);
\draw[] (c12)--(b4);
\draw[] (b4)--(s);

% Sixth unit
\draw[] (c16)--(s);
\draw[] (c17)--(b6);
\draw[] (c18)--(b6);
\draw[] (b6)--(s);

%guard movements
%guard movements
\draw[thick,dashed,brown,-{Triangle}]
($(s)+(-0.05,-0.27)$) -- ($(c7)+(-0.16,0.1)$) ;

\draw[thick,dashed,brown,-{Triangle}]
($(c10)+(-0.1,0.15)$) -- ($(s)+(0.25,0)$) ;

\draw[thick,dashed,brown,-{Triangle}]
($(b4)+(0.15,0.05)$) -- ($(c11)+(-0.1,0.15)$) ;

\draw[thick,dashed,brown,-{Triangle}]
($(b3)+(0.15,0.05)$) -- ($(c9)+(-0.05,0.15)$) ;

\draw[thick,dashed,brown,-{Triangle}]
($(c6)+(0.1,0.1)$) -- ($(b2)+(0.12,-0.1)$) ;

\draw[thick,dashed,brown,-{Triangle}]
($(c8)+(-0.1,0)$) -- ($(b3)+(-0.05,-0.1)$) ;

%\draw[thick,dashed,gray,-{Triangle}]($(a20)+(-0.3,0.3)$) to [out=100, in=0] ($(s)+(0.6,-0.2)$) ;
\scoped[every node/.style=] \node at (0,-2.39) {Brown movement};
\end{tikzpicture}
\end{minipage}

\hspace{0.3cm}

%fourth minipage %%%%%%%%%%%%%%%%%%%%%%%%%%%%%%%%%%%%%%%%%%%%% 222222
\begin{minipage}[c]{6.5cm}
   \centering 
\begin{tikzpicture}[scale=1.4,
    label distance= -0.1cm,
    every node/.style={circle,fill=black,inner sep=2pt}]

%circle edges
\draw[line width=.45pt]
    (-0.330,1.871)
    arc[start angle=100, end angle=200, radius=1.9];
\draw[dashed,line width=.45pt]
    (-1.785,-0.650)
    arc[start angle=200, end angle=220, radius=1.9];
\draw[line width=.45pt]
    (-1.456,-1.221)
    arc[start angle=220, end angle=380, radius=1.9];
\draw[dashed,line width=.45pt]
    (1.785,0.650)
    arc[start angle=380, end angle=460, radius=1.9];

\node[fill=green!60!black,label=above right:$s$] (s) at (0,0) {};
% Vertices of the outer cycle
% Green vertices carry guards
\node[fill=green!60!black,label=left:$b_j$] (c2) at (-1.900,0) {};
\node[fill=green!60!black,label=left:$c_j$] (c3) at (-1.785,-0.650) {};
\node[ label= left:$a_{i-2}$] (c4) at (-1.456,-1.221) {};
\node[fill=green!60!black,label={[label distance= -0.3cm] below:$b_{i-2}$}] (c5) at (-0.950,-1.645) {};
\node[fill=green!60!black,label={[label distance= -0.3cm] below:$c_{i-2}$}] (c6) at (-0.330,-1.871) {};
\node[label={[label distance= -0.3cm] below:$a_{i-1}$}] (c7) at (0.330,-1.871) {};
\node[fill=green!60!black,label=below right:$b_{i-1}$] (c8) at (0.950,-1.645) {};
\node[label= right:$c_{i-1}$] (c9) at (1.456,-1.221) {};
\node[fill=green!60!black,label= right:$a_i$] (c10) at (1.785,-0.650) {};
\node[label= right:$b_i$] (c11) at (1.900,0) {};
\node[fill=green!60!black, label = right:$c_i$] (c12) at (1.785,0.650) {};
\node[label={ [label distance=-0.3 cm] above:$a_{j-1}$ } ] (c16) at (-0.330,1.871) {};
\node[fill=green!60!black,label={[label distance=-0.2cm]above left:$b_{j-1}$}] (c17) at (-0.950,1.645) {};
\node[fill=green!60!black,label= left:$c_{j-1}$] (c18) at (-1.456,1.221) {};
\node[label= left:$a_j$] (c1) at (-1.785,0.650) {};

%inbetween vertices -.7 -.2  
\node[label= above: $d_j$] (b1) at (-1.200,-0.2) {};
\node[fill=green!60!black,label=above right:$d_{i-1}$] (b3) at (0.773,-0.939) {};
\node[fill=green!60!black,label= above: $d_i$] (b4) at (1.200,0.2) {};
\node[label= right:$d_{j-1}$] (b6) at (-0.773,0.939) {};
\node[label= left: $d_{i-2}$] (b2) at (-0.427,-1.139) {};
%\draw[line width=.45pt] (0,0) circle (1.9);

\draw[] (c1)--(s);
\draw[] (c2)--(b1);
\draw[] (c3)--(b1);
\draw[] (b1)--(s);

% Second unit i-2 unit
\draw[] (c4)--(s);
\draw[] (c5)--(b2);
\draw[] (c6)--(b2);
\draw[] (b2)--(s);

% Second unit
\draw[] (c7)--(s);
\draw[] (c8)--(b3);
\draw[] (c9)--(b3);
\draw[] (b3)--(s);

% Fourth unit
\draw[] (c10)--(s);
\draw[] (c11)--(b4);
\draw[] (c12)--(b4);
\draw[] (b4)--(s);

% Sixth unit
\draw[] (c16)--(s);
\draw[] (c17)--(b6);
\draw[] (c18)--(b6);
\draw[] (b6)--(s);

%guard movements
%guard movements
\draw[thick,dashed,violet,-{Triangle}]
($(s)+(0.11,-0.27)$) -- ($(b3)+(-0.16,0.05)$) ;

\draw[thick,dashed,violet,-{Triangle}]
($(c10)+(-0.1,0.15)$) -- ($(s)+(0.25,0)$) ;

\draw[thick,dashed,violet,-{Triangle}]
($(b4)+(0.15,0.05)$) -- ($(c11)+(-0.1,0.15)$) ;

\draw[thick,dashed,violet,-{Triangle}]
($(b3)+(0.15,0.05)$) -- ($(c9)+(-0.05,0.15)$) ;

\draw[thick,dashed,violet,-{Triangle}]
($(c6)+(0.1,0.1)$) -- ($(b2)+(0.12,-0.1)$) ;

\draw[thick,dashed,violet,-{Triangle}]
($(c8)+(-0.1,0.05)$) -- ($(c7)+(0.1,0.1)$) ;

%\draw[thick,dashed,gray,-{Triangle}]($(a20)+(-0.3,0.3)$) to [out=100, in=0] ($(s)+(0.6,-0.2)$) ;
\scoped[every node/.style=] \node at (0,-2.39) {Violet movement};
\end{tikzpicture}

\end{minipage}
}

\caption{Demonstration of two kinds of movements that can be performed while in configuration $C_i$ to reconfigure to configuration $C_{i-1}$.}
\label{fig:a_i-1_configurations}

\end{figure}

\begin{claim}
    For any $k \ge 4$, $\evc(G_k)= 2k+2$ and any optimal eternal vertex cover class of $G_k$ has at least $k$ configurations. 
\end{claim}

\begin{proof}
First, we will show that $\evc(G_k) \le 2k+2$.
For each $0 \le i \le k-1$, let $C_i= 
\left\{\, b_j, c_j \;\middle|\; 0 \leq j \leq k-1,\; j \neq i \text{ and } j \neq i-1 \,\right\}   \cup
\{s, b_{i-1}, d_{i-1}, a_i, c_i, d_i\}$.  Notice that for each $0 \le i \le k-1$, $C_i$ is a vertex cover of $G_k$ and $|C_i|=2k+2$. 
We claim that  
$\mathcal{C}= \{ C_i \mid 0\leq i \leq k-1 \}$ is an eternal vertex cover class of $G_k$. Since all configurations in $\mathcal{C}$ are symmetric, without loss of generality, let us assume that the current  configuration is $C_i$. It suffices to show that from configuration $C_i$, an attack on any edge can be defended successfully by moving to one of the configurations in $\mathcal{C}$. 

Figure~\ref{fig:unbound_configs_halin_guard_movements} and Figure~\ref{fig:a_i-1_configurations} together depict five basic types of movements which we will repeatedly use. One can easily verify that these movements are valid and the resulting configuration is in $\mathcal{C}$.
Let $uv$ be any attacked edge. If both $u,v \in C_i$, we can swap the guards and defend the attack while remaining in the same configuration $C_i$. Hence, from now on, let us assume $u \notin C_i$ and $v \in C_i$.

Let us first consider $u \in V(U_j)$, where $j \notin \{i, i-1, i+1\}$. Our defense strategy is to move to $C_j$, as discussed below.  
\begin{itemize}
    \item If the attacked edge is $a_j s$ or $d_j b_j$, then the attack can be defended by performing a red movement as shown in Figure~\ref{fig:unbound_configs_halin_guard_movements}.
    \item If the attacked edge is $ a_j c_{j-1}$ with $j \ne i+1$ or is the edge $d_j c_j$, then the attack can be defended by performing a blue movement as shown in Figure~\ref{fig:unbound_configs_halin_guard_movements}. 
    \item If the attacked edge is
    $d_j s$ or $a_j b_j$, then the attack can be defended by performing a yellow movement as shown in Figure~\ref{fig:unbound_configs_halin_guard_movements}.
\end{itemize}

If $u \in V(U_{i+1})$, the defense strategy is to move to $C_{i+1}$, as discussed below. 
\begin{itemize}
    \item If the attacked edge is $a_{i+1} s$ or $d_{i+1} b_{i+1}$, then perform the following movements: move $d_{i-1}$ to $c_{i-1}$, $a_i$ to $s$ and $s$ to $a_{i+1}$, $c_i$ to $d_i$ and
    $d_i$ to $b_i$,  $b_{i+1}$ to $d_{i+1}$. 
    \item If the attacked edge is $ a_{i+1} c_{i}$ or $d_{i+1} c_{i+1}$, 
    then perform the following movements: move guard from $c_i$ to $a_{i+1}$, $b_{i+1}$ to $c_{i+1}$ and $c_{i+1}$ to $d_{i+1}$, $d_{i-1}$ to $c_{i-1}$, $a_i$ to $b_i$.
      \item If the attacked edge is
    $d_{i+1} s$ or $a_{i+1} b_{i+1}$, then perform the following movements.  Move guard from $s$ to $d_{i+1}$, $b_{i+1}$ to $a_{i+1}$, 
    $a_i$ to $c_{i-1}$, 
    $d_{i-1}$ to $s$, $c_i$ to $b_i$.
\end{itemize}

Now, let us consider $u \in V(U_i)$. In this case, we fix a $j \notin \{i, i-1, i+1\}$ and defend the attack by moving to $C_j$, as discussed below. 
\begin{itemize}
    \item  To defend attack on $b_i d_i$, perform a red movement as shown in Figure~\ref{fig:unbound_configs_halin_guard_movements}.
    \item To defend attack on $b_i a_i$, perform a blue movement as shown in Figure~\ref{fig:unbound_configs_halin_guard_movements}. 
        \item To defend attack on $b_i c_i$, perform a yellow movement as shown in Figure~\ref{fig:unbound_configs_halin_guard_movements}. 
   \end{itemize}
Now, the only case to analyze is when $u \in V(U_{i-1})$.
\begin{itemize}
    \item To defend an  attack on $c_{i-1} a_i$, perform a yellow movement, moving to a configuration $C_j$, where $j \notin \{i, i+1, i-1\}$ as shown in Figure~\ref{fig:unbound_configs_halin_guard_movements}. 
    \item To defend   attacks on $a_{i-1} s$ or $c_{i-1} d_{i-1}$, perform a brown movement as shown in Figure~\ref{fig:a_i-1_configurations}, moving to  configuration $C_{i-1}$.
    \item To defend   attacks on $a_{i-1} b_{i-1}$, perform a violet movement as shown in Figure~\ref{fig:a_i-1_configurations}, moving to  configuration $C_{i-1}$. 
    \item To defend   attacks on $c_{i-1} b_{i-1}$, perform a blue movement as shown in Figure~\ref{fig:unbound_configs_halin_guard_movements}, moving to  configuration $C_{j}$, where $j \notin \{i, i+1, i-1\}$. 
\end{itemize}
This shows that each $C_i$ is a safe configuration and hence, $\mathcal{C}$ forms an eternal vertex cover class of $G_k$ in which for each $i$, $|C_i|=2k+2$. Since we also know $\evc(G_k) > 2k+1 = \mvc(G_k)$, this shows, in fact $\evc(G_k) = 2k+2$, as claimed. 

 Now, it remains to show that for a successful defense strategy on $G_k$ using only $2k+2$ guards, at least $k$ distinct configurations are required.
 Let $\mathcal{C}^*$ be any eternal vertex cover class of $G_k$ of size $2k+2$. First, observe that, since vertex $s$ has degree $2k$, $s$ should be in every configuration of $\mathcal{C}^*$. Otherwise, the configuration needs to $2k$ neighbours of $s$ and additionally one guard each to cover the edge $b_ic_i$ in each unit. This means that a vertex cover of $G_k$ that does not contain $s$ must of size at least $3k$. Hence, $s$ is in every configuration of $\mathcal{C}^*$.  In each unit $i$, at least two vertices of the triangle $b_i c_i d_i$ should be in every configuration. This means that for any configuration $C \in \mathcal{C}^*$, the total number of guards on vertices of the set $\{s\} \cup \{ b_i,c_i,d_i \mid 0 \leq i \leq k-1 \}$ is at least $2k+1$ and the total number of guards on the vertex set $A=\{a_i \mid 0 \leq i \leq k-1 \}$ is at most one. Since $|A|=k$ and every vertex of $A$ must be in at least one configuration of $\mathcal{C}^*$, we conclude that there must be at least $k$ distinct configurations in $\mathcal{C}^*$. This completes the proof.
 \qed
\end{proof}
From this claim and the fact that $|V(G_k)|=4k+1$, we have the following theorem.
\begin{theorem}
There is an infinite family of Halin graphs such that for each graph $G$ in the family, any successful defense strategy using $\evc(G)$ guards requires  $\Omega(|V(G)|)$ configurations.     
\end{theorem}

%\bibliography{references} 

\end{document}